\PassOptionsToPackage{unicode}{hyperref}
\PassOptionsToPackage{hyphens}{url}
\PassOptionsToPackage{dvipsnames,svgnames,x11names}{xcolor}
\documentclass[
  a4paper,
  10pt,
]{article}
\usepackage[a4paper,top=2.5cm,bottom=2.5cm,left=3.7cm,right=3.7cm]{geometry}
\usepackage{float}
\usepackage{amsmath,amssymb}
\usepackage{lmodern}
\usepackage{iftex}
\ifPDFTeX
  \usepackage[T1]{fontenc}
  \usepackage[utf8]{inputenc}
  \usepackage{textcomp} 
\else 
  \usepackage{unicode-math}
  \defaultfontfeatures{Scale=MatchLowercase}
  \defaultfontfeatures[\rmfamily]{Ligatures=TeX,Scale=1}
\fi
\IfFileExists{upquote.sty}{\usepackage{upquote}}{}
\IfFileExists{microtype.sty}{
  \usepackage[]{microtype}
  \UseMicrotypeSet[protrusion]{basicmath} 
}{}
\makeatletter
\@ifundefined{KOMAClassName}{
  \IfFileExists{parskip.sty}{%
    \usepackage{parskip}
  }{
    \setlength{\parindent}{0pt}
    \setlength{\parskip}{6pt plus 2pt minus 1pt}}
}{
  \KOMAoptions{parskip=half}}
\makeatother
\usepackage{xcolor}
\usepackage{color}
\usepackage{fancyvrb}

\DefineVerbatimEnvironment{Highlighting}{Verbatim}{commandchars=\\\{\},fontsize=\small}
\newenvironment{Shaded}{}{}

\newcommand{\KeywordTok}[1]{\textcolor[rgb]{0.00,0.44,0.13}{\textbf{#1}}}
\newcommand{\NormalTok}[1]{#1}
\newcommand{\OperatorTok}[1]{\textcolor[rgb]{0.40,0.40,0.40}{#1}}

\usepackage{graphicx}
\makeatletter
\def\maxwidth{\ifdim\Gin@nat@width>\linewidth\linewidth\else\Gin@nat@width\fi}
\def\maxheight{\ifdim\Gin@nat@height>\textheight\textheight\else\Gin@nat@height\fi}
\makeatother
\setkeys{Gin}{width=\maxwidth,height=\maxheight,keepaspectratio}
\makeatletter
\def\fps@figure{htbp}
\makeatother
\NewDocumentCommand\citeproctext{}{}
\NewDocumentCommand\citeproc{mm}{%
  \begingroup\def\citeproctext{#2}\cite{#1}\endgroup}
\makeatletter
 \let\@cite@ofmt\@firstofone
 \def\@biblabel#1{}
 \def\@cite#1#2{{#1\if@tempswa , #2\fi}}
\makeatother
\newlength{\cslhangindent}
\newlength{\csllabelwidth}
\newenvironment{CSLReferences}[2] 
 {\begin{list}{}{%
  \setlength{\itemindent}{0pt}
  \setlength{\leftmargin}{0pt}
  \setlength{\parsep}{0pt}
  \ifodd #1
   \setlength{\leftmargin}{\cslhangindent}
   \setlength{\itemindent}{-1\cslhangindent}
  \fi
  \setlength{\itemsep}{#2\baselineskip}}}
 {\end{list}}
\usepackage{calc}

\ifLuaTeX
\usepackage[bidi=basic]{babel}
\else
\usepackage[bidi=default]{babel}
\fi
\babelprovide[main,import]{american}

\def\languageshorthands#1{}
\ifLuaTeX
  \usepackage{selnolig}  
\fi
\IfFileExists{bookmark.sty}{\usepackage{bookmark}}{\usepackage{hyperref}}
\IfFileExists{xurl.sty}{\usepackage{xurl}}{} 
\hypersetup{
  pdftitle={NeoN: A domain specific language for computational fluid
dynamics},
  pdfauthor={Dheeraj Raghunathan, Chih-Ta Wang, Hendrik Hetmann, Andrei
Maftei, Jakob Niessner, Bevan Jones, Gregor Weiss, Marcel Koch,
Yu-Hsiang Tsai, Henning Scheufler, Gregor Olenik},
  pdflang={en-US},
  colorlinks=true,
  linkcolor={Maroon},
  filecolor={Maroon},
  citecolor={Blue},
  urlcolor={Blue},
  pdfcreator={LaTeX via pandoc}}

\title{NeoN: A domain specific language for computational fluid
dynamics}

\definecolor{c53baa1}{RGB}{83,186,161}
\definecolor{c202826}{RGB}{32,40,38}

\usepackage[affil-it]{authblk}
\usepackage{orcidlink}
\author[1%
  ]{Dheeraj Raghunathan%
    \,\orcidlink{0009-0003-4854-6328}\,%
    }
\author[1%
  ]{Chih-Ta Wang%
    \,\orcidlink{0009-0005-0721-7274}\,%
    }
\author[2%
  ]{Hendrik Hetmann%
    }
\author[1%
  ]{Andrei Maftei%
    \,\orcidlink{0009-0008-4946-9842}\,%
    }
\author[3%
  ]{Jakob Niessner%
    \,\orcidlink{0000-0002-4352-3368}\,%
    }
\author[4%
  ]{Bevan Jones%
    \,\orcidlink{0000-0002-8421-1504}\,%
    }
\author[5%
  ]{Gregor Weiss%
    \,\orcidlink{0000-0002-4345-4091}\,%
    }
\author[6%
  ]{Marcel Koch%
    \,\orcidlink{0009-0004-8333-9313}\,%
    }
\author[1%
  ]{Yu-Hsiang Tsai%
    \,\orcidlink{0000-0001-5229-3739}\,%
    }
\author[4%
  ]{Henning Scheufler%
    \,\orcidlink{0000-0003-1578-9772}\,%
    }
\author[1%
  ]{Gregor Olenik%
    \,\orcidlink{0000-0002-0128-3933}\,%
    }

\affil[1]{Technical University of Munich, Germany%
  }
\affil[2]{Upstream CFD GmbH, Germany%
  }
\affil[3]{Technical University of Darmstadt, Germany%
  }
\affil[4]{Independent Researcher, Germany%
  }
\affil[5]{High-Performance Computing Center Stuttgart (HLRS), Germany%
  }
\affil[6]{Karlsruhe Institute of Technology, Germany%
  }
\date{18th November, 2026.}

\begin{document}
\maketitle

\section{Summary}\label{summary}

NeoN is an open-source \texttt{C++20}-compliant library for developing
high-performance computational fluid dynamics (CFD) software on
heterogeneous GPU and multicore CPU systems. It provides a domain
specific language (DSL) for expressing partial differential equations
through finite-volume operators, while retaining fine-grained control
over discretisation, matrix assembly and execution. Discretisation
policies generate stencil coefficients, which are assembled into
standard sparse matrix formats (e.g., CSR) and solved using external
linear solver backends such as Ginkgo. NeoN utilises lazy evaluation to
defer matrix assembly until execution. This architecture avoids
unnecessary temporaries during matrix assembly and enables optimisations
on the abstract syntax tree (AST), for example via fused GPU kernels
with higher arithmetic intensity. Additionally, NeoN is designed to be
integrated into other CFD frameworks through its API. To ensure
performance across architectures while guaranteeing correct results,
NeoN employs a robust continuous integration system that includes
automated build validation, extensive GPU compatibility testing on AMD,
NVIDIA, and Intel GPUs, and automated benchmarking.

\section{Statement of Need}\label{statement-of-need}

The finite volume method (FVM) is a widely used discretisation approach
in academic and industrial CFD applications due to its exact local
conservation, robustness and flexibility. However, many of the widely
used CFD frameworks were originally designed for single-core or
moderately parallel CPU architectures. Since the development of
classical open-source FVM codes like OpenFOAM
(\citeproc{ref-weller1998}{Weller et al., 1998}) and
\texttt{code\_saturne} (\citeproc{ref-archambeau2004}{Archambeau et al.,
2004}), computer hardware has evolved significantly: floating-point
operations have become relatively inexpensive, while data movement has
emerged as the primary performance bottleneck. Modern high-performance
computing (HPC) platforms are inherently parallel, with hierarchical
memory systems and accelerator-centric architectures, where performance
is often limited by memory bandwidth rather than raw compute capability
- an issue particularly relevant for CFD workflows, which are typically
memory-bound with low arithmetic intensity. Accelerator-based
architectures are increasingly adopted in modern HPC systems for
scientific computing and AI, but legacy CFD codes often rely on
backend-specific adaptations or refactoring, which complicate
performance optimisation on such architectures
(\citeproc{ref-olenik2024}{Olenik et al., 2024}).

NeoN targets this gap by providing a versatile performance-portable CFD
core that seamlessly integrates GPU-native data structures and
finite-volume operator abstractions within a unified programming model.
Using Kokkos (\citeproc{ref-trott2022}{Trott et al., 2022}) to implement
a platform-portable parallelisation layer and a domain-specific
interface for discretisation operators, NeoN enables the creation of
modern CFD solvers, as demonstrated in NeoFOAM
(\citeproc{ref-neofoam}{NeoFOAM developers, 2026}). These solvers can
efficiently target a variety of CPU-GPU architectures without being
restricted to a single hardware backend or requiring duplicate numerical
implementations. Additionally, through its companion project NeoFOAM,
NeoN facilitates progressive modernisation of legacy solvers, including
OpenFOAM-based codes, with minimal refactoring.

\section{State of the Field}\label{state-of-the-field}

Over the past two decades, significant efforts have been devoted to
developing an abstraction mechanism and domain-specific representations
for FVM codes. Early CFD frameworks, such as OpenFOAM, introduced
object-oriented tensorial abstractions (\citeproc{ref-weller1998}{Weller
et al., 1998}) in \texttt{C++}, enabling finite-volume discretisations
to be expressed in a compact and expressive form that has seen
widespread industrial adoption. Despite their success, these
abstractions are typically integrated within solver-specific
infrastructures, making it difficult to reuse finite-volume components
or achieve interoperability between independently developed CFD
frameworks. This tight coupling also shapes accelerator support in
OpenFOAM. Initiatives include offloading linear solvers using PETSc4FOAM
(\citeproc{ref-bna2020}{Bnà et al., 2020}) and OGL
(\citeproc{ref-olenik2024}{Olenik et al., 2024}), as well as broader
offloading capabilities through OpenMP target directives
(\citeproc{ref-tandon2024}{Tandon et al., 2024}) and standard C++
execution policies introduced in OpenFOAM v2606
(\citeproc{ref-kumar2026}{Kumar et al., 2026}). However, these solutions
remain specific to OpenFOAM and do not facilitate the development of
reusable, performance-portable finite-volume components across different
CFD frameworks. Embedded DSLs like Life
(\citeproc{ref-prudhomme2007}{Prud'homme, 2007}) demonstrate improved
expressiveness of numerical formulations, yet struggle with
solver-agnostic semantics and performance portability. In contrast,
external DSLs and code-generation frameworks - such as ExaSlang
(\citeproc{ref-kuckuk2016}{Kuckuk \& Köstler, 2016}), ExaStencils
(\citeproc{ref-lengauer2014}{Lengauer et al., 2014}) and Dawn
(\citeproc{ref-osuna2020}{Osuna et al., 2020}) - have enabled aggressive
optimisation of stencil-based operators
(\citeproc{ref-kuckuk2017}{Kuckuk et al., 2017}). However, they are
restricted to structured discretisations and predefined numerical
patterns, and are not designed to support the unstructured FV methods
prevalent in general-purpose and industrial CFD. Recent efforts, such as
Finch (\citeproc{ref-heisler2022}{Heisler et al., 2022}) and ProtoX
(\citeproc{ref-mankad2024}{Mankad et al., 2024}), offer high performance
portability, although they remain closely tied to specific solver
frameworks, grid structures, or code-generation pipelines. The existing
works demonstrate that core finite-volume concepts - such as flux
evaluation, control-volume integration, and discrete operators - can be
expressed at a high level and optimised effectively when decoupled. Yet,
a persistent gap remains: the lack of a modular CFD core that integrates
high-level finite-volume abstractions with performance-portable
execution on heterogeneous CPU-GPU architectures. NeoN aims to address
this gap by combining the usability of embedded DSLs with the
optimisation potential of external DSL approaches through a high-level
finite-volume operator interface with lazy evaluation and
performance-portable execution on heterogeneous architectures.

\section{Software Design}\label{software-design}

\begin{figure}
\centering
\includegraphics[width=1\linewidth,height=\textheight,keepaspectratio]{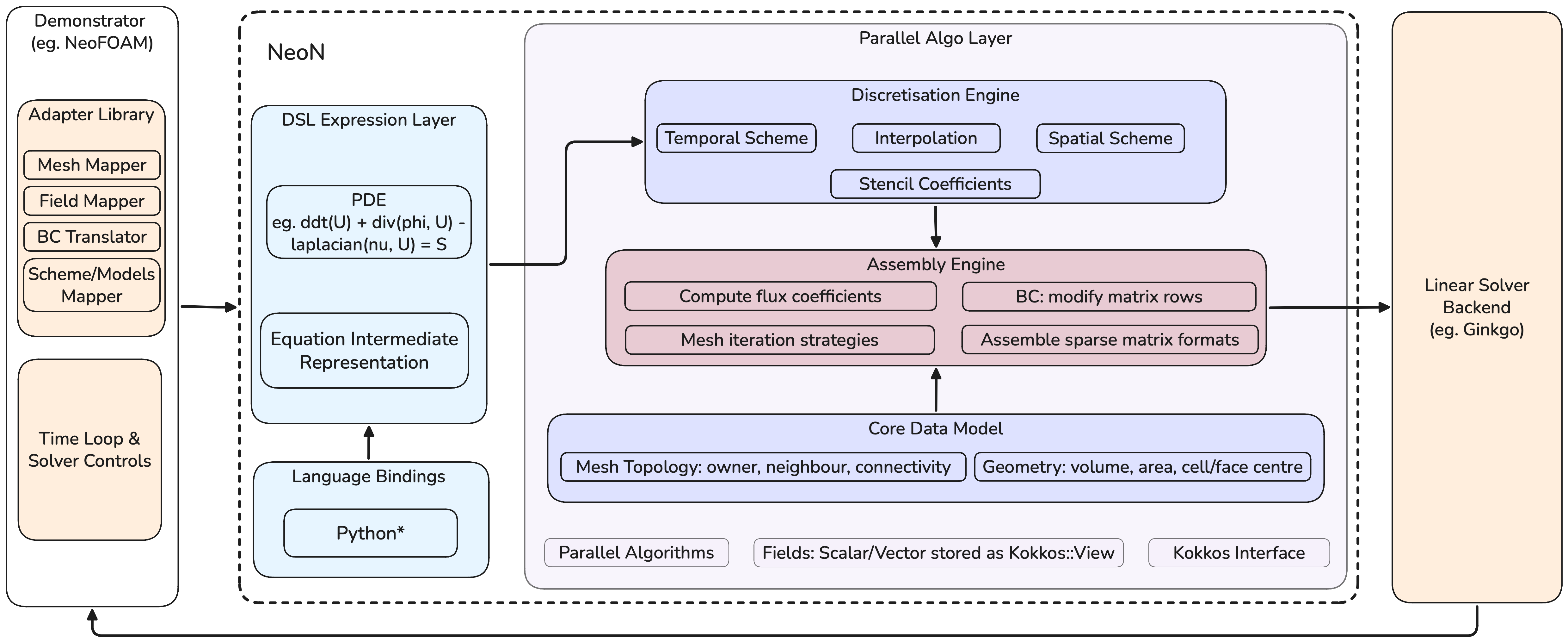}
\caption{Design overview of the NeoN software
architecture.\label{fig:neon-arch}}
\end{figure}

NeoN is built around a layered, modular architecture as illustrated in
\autoref{fig:neon-arch}. Its design cleanly separates the distinct
stages: DSL-based equation representation, discretisation, matrix
assembly, and linear solver. This separation allows each layer to evolve
independently, making the framework highly extensible and maintainable.
At the heart of NeoN is a \texttt{C++} embedded DSL that allows users to
express partial differential equations in a form close to their
mathematical representation, while the corresponding finite-volume
discretisation is performed internally by the framework.

Differential operators like \texttt{ddt}, \texttt{div},
\texttt{laplacian}, or \texttt{grad} can be composed directly into
equation expressions, for example:

\begin{Shaded}
\begin{Highlighting}[]
\KeywordTok{auto}\NormalTok{ expr }\OperatorTok{=}\NormalTok{ dsl}\OperatorTok{::}\NormalTok{imp}\OperatorTok{::}\NormalTok{ddt}\OperatorTok{(}\NormalTok{U}\OperatorTok{)} \OperatorTok{+}\NormalTok{ dsl}\OperatorTok{::}\NormalTok{imp}\OperatorTok{::}\NormalTok{div}\OperatorTok{(}\NormalTok{phi}\OperatorTok{,}\NormalTok{ U}\OperatorTok{)} \OperatorTok{{-}}\NormalTok{ dsl}\OperatorTok{::}\NormalTok{imp}\OperatorTok{::}\NormalTok{laplacian}\OperatorTok{(}\NormalTok{nu}\OperatorTok{,}\NormalTok{ U}\OperatorTok{);}
\end{Highlighting}
\end{Shaded}

{\centering
Listing 1: Example expression with multiple differential
operators.\par}

Here, \texttt{imp} and \texttt{exp} denote implicit and explicit
operators: implicit operators contribute coefficients to the system
matrix, whereas explicit operators are evaluated from the known field
values and contribute to the right-hand side. They are analogous to
OpenFOAM's \texttt{fvm} and \texttt{fvc}, respectively, but unlike
these, neither is evaluated eagerly. Instead, NeoN employs lazy
evaluation to build an intermediate representation that is later
interpreted by the discretisation engine. This approach avoids
unnecessary temporary allocations and reduces memory traffic. Thus, the
expression shown in Listing 1 is only fully assembled when an operation
like \texttt{solve(expr,\ …)} requires the assembly.

The discretisation engine then applies selected temporal and spatial
schemes to generate local stencil contributions for the finite-volume
formulation. The core data model encapsulates mesh topology, geometric
metrics, and scalar or vector fields in performance-portable memory
abstractions. These contributions are then forwarded to an assembly
engine that constructs a linear system of equations in common sparse
matrix storage formats such as CSR and COO, rather than solver-specific
representations. This design choice improves interoperability with
external solver libraries. NeoN integrates Ginkgo
(\citeproc{ref-anzt2022}{Anzt et al., 2022};
\citeproc{ref-ginkgo}{Ginkgo developers, 2026}) to solve the resulting
sparse linear systems, providing access to portable and scalable
iterative solvers and preconditioners. High-level workflow concerns such
as time loops, solver control, and I/O are intentionally handled outside
the core library by external applications. The \texttt{Demonstrator}
(e.g.~NeoFOAM) illustrates how NeoN can be integrated into
OpenFOAM-style workflows. Importantly, NeoN operates independently of
OpenFOAM, and its Python bindings facilitate access to the DSL without
NeoFOAM.

\section{Performance Evaluation}\label{performance-evaluation}

\begin{figure}[H]
\centering
\includegraphics[width=1\linewidth,height=\textheight,keepaspectratio]{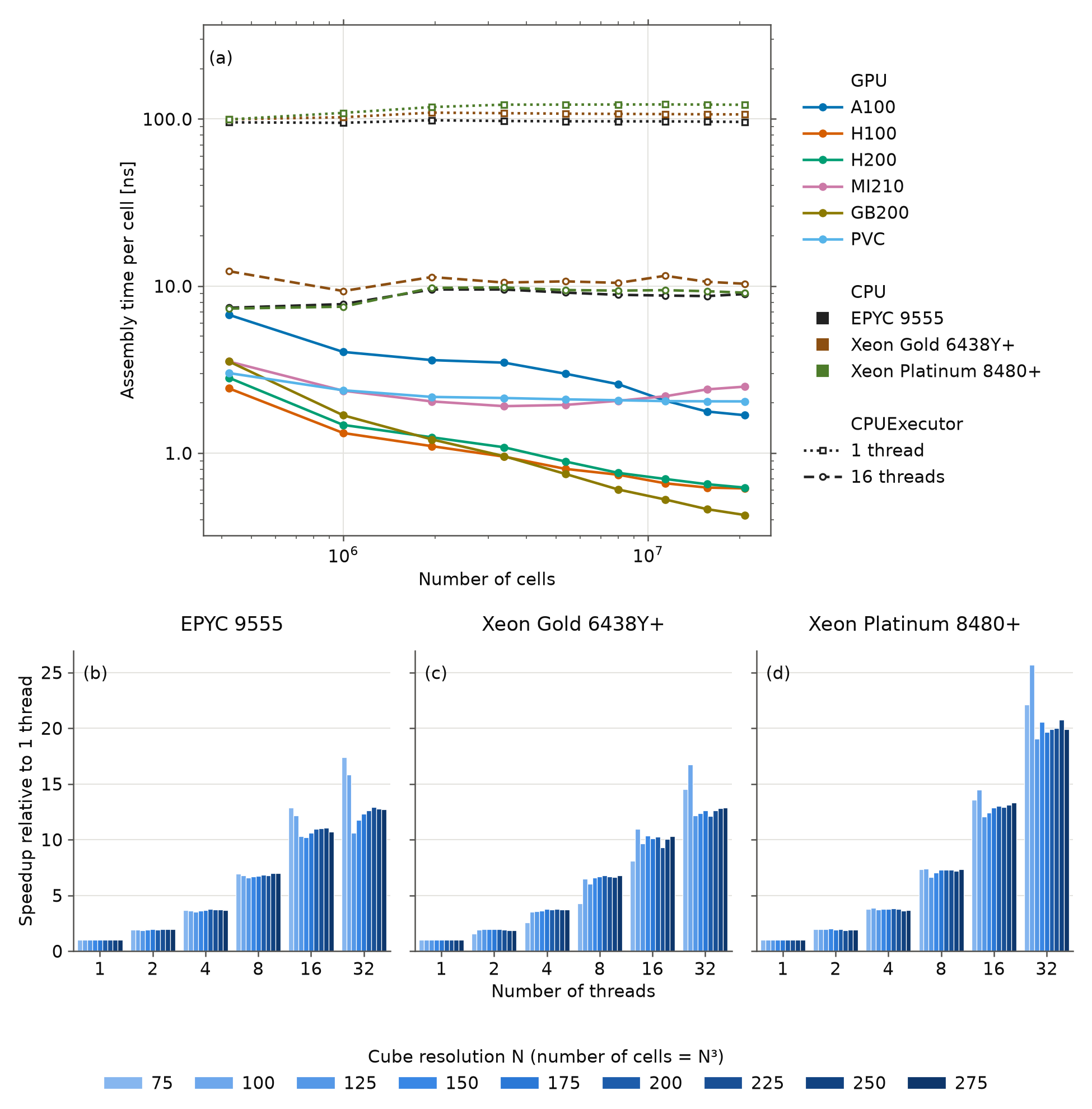}
\caption{Computational performance evaluating a simplified momentum
transport equation. (a): required assembly time per cell for different
grid resolutions on a single core and using 16 threads of three CPUs,
and on NVIDIA A100, H100, H200 and GB200, AMD MI210, and Intel Data
Center GPU Max 1100 (PVC) GPUs. (b)--(d): speed-up relative to a single
core for different numbers of threads across various grid resolutions on
each CPU.\label{fig:neon-performance}}
\end{figure}

To evaluate the performance of NeoN, the wall-clock time required for
the matrix assembly of the expression defined in Listing 1 (a simplified
momentum transport equation) is measured across multiple hardware
backends and problem sizes. The computational domain consists of a unit
cube discretised using a uniform hexahedral mesh with varying
resolutions. Benchmarks are conducted on representative high-performance
computing hardware, including AMD EPYC 9555 (64 cores), Intel Xeon Gold
6438Y+ (32 cores) and Intel Xeon Platinum 8480+ (56 cores) processors,
NVIDIA A100, H100, H200 and GB200 GPUs, an AMD MI210 GPU, and an Intel
Data Center GPU Max 1100 (PVC). \autoref{fig:neon-performance}(a)
reports the assembly time per cell for different grid resolutions,
comparing single-core CPU execution, multi-core CPU execution (16
threads), and GPU execution on an A100, H100, H200, GB200, MI210 and PVC
device. The results indicate that GPU acceleration reduces the assembly
time per cell relative to single-core CPU execution by a factor of
approximately 15 to 290, depending on the device and grid resolution,
with the largest gains on the GB200 for the finest grids.

In addition, strong scaling experiments using the OpenMP backend on up
to 32 CPU cores are presented in \autoref{fig:neon-performance}(b)--(d).
Up to eight threads, the speedup is close to linear. At 16 and 32
threads, speedups of approximately 11x and 13x are achieved for most
resolutions on the EPYC 9555 and Xeon 6438Y+, and approximately 13x and
20x on the Xeon 8480+. The diminishing gains beyond 16 threads are
attributed to memory bandwidth limitations leading to increased
contention among threads.

\section{Research Impact Statement}\label{research-impact-statement}

NeoN has documented use in the EXASIM research project
(\citeproc{ref-exasim-report}{Olenik \& Anzt, 2026}), where it is
presented as an approach for GPU-based assembly of finite-volume
operators on heterogeneous CPU/GPU systems. This demonstrates its use in
active CFD research workflows.

\section{AI Usage Disclosure}\label{ai-usage-disclosure}

NeoN's architecture, core abstractions, and numerical foundations were
developed prior to the introduction of AI coding assistants into the
project workflow. Recently, contributors, including some of the authors,
have used GitHub Copilot and Anthropic's Claude models for selected
tasks such as automated review fixes, CI and packaging scripts,
individual features with tests, and performance refactoring; these
commits are marked with co-author trailers. Additionally, OpenAI's
GPT-5.4 has been used to enhance the clarity, conciseness, and
grammatical accuracy of the manuscript. All AI-assisted contributions
were reviewed and approved by human maintainers, who remained
responsible for the software's design, correctness, and scientific
accuracy. The authors take full responsibility for both the software and
the manuscript.

\section{Acknowledgements}\label{acknowledgements}

The authors thank Prof.~Hartwig Anzt (Chair of Computational
Mathematics, Technical University of Munich) for his leadership in
establishing NeoN as part of the EXASIM initiative and for his continued
scientific guidance and supervision.

Parts of this work were supported by the German Federal Ministry of
Education and Research (grant number 16ME0676K).

\section*{References}\label{references}
\addcontentsline{toc}{section}{References}

\protect\phantomsection\label{refs}

\end{document}